\let\BGOKernelLabel\label
\documentclass[aps,pra,10pt,twocolumn,superscriptaddress,floatfix]{revtex4-2}
\let\label\BGOKernelLabel

\usepackage{iftex}
\ifPDFTeX
  \usepackage[T1]{fontenc}
  \usepackage{lmodern}
\fi
\usepackage{amsmath,amssymb,amsthm,bm,graphicx}
\usepackage[
    colorlinks=true,
    citecolor=blue,
    linkcolor=red,
    urlcolor=blue
]{hyperref}

\newcommand{\Tr}{\operatorname{Tr}}
\newcommand{\ket}[1]{|#1\rangle}
\newcommand{\bra}[1]{\langle #1|}
\newtheorem{theorem}{Theorem}
\newtheorem{proposition}{Proposition}

\begin{document}

\title{Exact information-energy cost of CHSH nonlocality and KCBS contextuality}

\author{G.~Baris~Bagci}
\affiliation{Department of Physics, Mersin University, 33343 Mersin, T\"urkiye}
\author{Ali~Can~G\"unhan}
\email[Contact author: ]{alicangunhan@mersin.edu.tr}
\affiliation{Department of Physics, Mersin University, 33343 Mersin, T\"urkiye}
\author{Thomas~Oikonomou}
\affiliation{Institute of Nanoscience and Nanotechnology, National Center for Scientific Research ``Demokritos,'' 15341 Agia Paraskevi, Athens, Greece}

\date{December 12, 2026}

\begin{abstract}
We determine the least incompatibility of projective measurements needed to reach a prescribed violation of the Clauser--Horne--Shimony--Holt (CHSH) and Klyachko--Can--Binicio\u{g}lu--Shumovsky (KCBS) inequalities, with incompatibility quantified by the mutual information energy $E=d^{-1}\sum_{i,j}\Tr(P_iQ_jP_iQ_j)$ of two projective measurements $\{P_i\}$ and $\{Q_j\}$ in dimension $d$. The cost of a configuration is the sum of $-\log_2E$ over the pairs of measurement contexts that share an observable. Because of the factor $1/d$, a commuting direct summand dilutes the cost, and the infimum is zero at every attainable violation $\beta$ when the dimension is unrestricted. In fixed dimension the trade-off is nontrivial. On two qubits the minimum CHSH cost is $4\log_2[8/(12-\beta^2)]$. For rank-one qutrit KCBS measurements we obtain the minimum cost in closed form for every violation: at fixed violation the product of the five context energies is a strictly monotone function of a second overlap invariant, whose extrema are mirror-symmetric pentagons. The regular pentagram is the unique maximizer of the cost over all rank-one qutrit configurations, with $5\log_2[3/(11-4\sqrt5)]\simeq2.727$ bits. Without the dimension normalization, the deficit $\mathcal D$, half the sum of squared Hilbert--Schmidt norms of the context-projector commutators, obeys the sharp, dimension-independent CHSH bound $\mathcal D\ge2(\beta^2-4)$. For the qutrit pentagon we also obtain the minimum deficit at every violation. For the seven- and nine-cycles on a qutrit, we give the exact endpoint costs and construct stepwise upper bounds from explicit projectors at 13 interior targets per cycle.
\end{abstract}
\maketitle

\section{Introduction}

Violations of Bell and noncontextuality inequalities \cite{Bell1964,CHSH1969,KochenSpecker1967,KCBS2008} require incompatible measurements \cite{WolfPerezGarciaFernandez2009,XuCabello2019,GuhneRMP2023}. How much incompatibility a given violation requires depends on how incompatibility is quantified. For the Clauser--Horne--Shimony--Holt (CHSH) inequality, tight relations are known in terms of commutators \cite{Landau1987,SeevinckUffink2007}, complementarity \cite{Banik2013}, and effective anticommutators \cite{KaniewskiWehner2016}.  Wu recently obtained bounds for CHSH and the Klyachko--Can--Binicio\u{g}lu--Shumovsky (KCBS) pentagon using measurement-order scores that reduce to commutator norms for sharp dichotomic observables \cite{Wu2026}. Here we answer the question for the mutual information energy of Refs.~\cite{GunhanGedik2026,GunhanAksoyGedik2026}.

The mutual information energy (MIE) extends Onicescu's information energy of a probability distribution \cite{Onicescu1966} to a pair of projective measurements. It was introduced in Ref.~\cite{GunhanGedik2026}; Ref.~\cite{GunhanAksoyGedik2026} developed its logarithmic form $S_2$ and its additive composition over the contexts of a scenario, and evaluated $S_2$ for the regular KCBS pentagram ($\simeq2.7266$ bits) and for two choices of CHSH settings. Those works did not ask which configurations minimize $S_2$ at a given violation.  The KCBS pentagon geometry and its one-parameter spectrum were obtained by Badzi\k{a}g \emph{et al.} \cite{Badziag2011}. Soeda \emph{et al.} used this spectrum to compare KCBS and CHSH for biphoton states \cite{Soeda2013}. Those spectral results fix the violation, while leaving freedom to distribute the five chord overlaps. We use that freedom to determine the exact minimum of the information-energy cost.

Our results are as follows. (i) The $1/d$ normalization of the MIE precludes a positive dimension-independent lower bound: when the dimension is unrestricted, the infimum of the cost at fixed violation is zero (Proposition~\ref{prop:dilution}). (ii) On two qubits we obtain the minimum CHSH cost (Theorem~\ref{thm:chsh}), a direct consequence of Landau's identity \cite{Landau1987}, and for arbitrary finite local dimensions a sharp CHSH bound on the unnormalized commutator deficit $\mathcal D$ (Proposition~\ref{prop:deficit}).  (iii) For rank-one qutrit KCBS measurements we obtain the minimum cost in closed form at every violation and show that the regular pentagram is the unique maximizer of the cost (Theorem~\ref{thm:kcbs}); the pentagon that minimizes the cost also minimizes the deficit [Eq.~\eqref{eq:kcbsunnorm}].  The proof uses the known spectral parameter to reduce the optimization to one symmetric polynomial of the squared chord overlaps. (iv) For the seven- and nine-cycles we use numerical searches to find candidates and exact arithmetic to verify upper bounds at the sampled targets. Monotonicity extends them to the intervening intervals. At the quantum endpoint, the odd-cycle self-test fixes the cost. Section~\ref{sec:setting} fixes the definitions, Secs.~\ref{sec:dilute}--\ref{sec:longer} contain results (i)--(iv), and Sec.~\ref{sec:conclusion} concludes. Appendix~\ref{app:algebra} collects the algebra.

\section{Information energy and cycle scenarios}
\label{sec:setting}

Consider two projective measurements $\{P_i\}$ and $\{Q_j\}$ on $\mathbb C^d$, i.e., two families of mutually orthogonal projectors with $\sum_iP_i=\sum_jQ_j=\openone$, where $\openone$ is the identity; the projectors need not have rank one. Their mutual information energy and its logarithmic form are \cite{GunhanGedik2026,GunhanAksoyGedik2026}
\begin{equation}
E=\frac1d\sum_{i,j}\Tr(P_iQ_jP_iQ_j),\qquad
S_2=-\log_2 E ,
\label{eq:E}
\end{equation}
where $\Tr$ denotes the trace. One has $1/d\le E\le1$ \cite{GunhanAksoyGedik2026}. We call $E$ the information energy for short and $S_2$, measured in bits, the incompatibility cost of the pair.
The commutator identity \cite{GunhanAksoyGedik2026}
\begin{equation}
1-E=\frac1{2d}\sum_{i,j}\|[P_i,Q_j]\|_{\rm HS}^{2},
\label{eq:comm}
\end{equation}
with $[X,Y]=XY-YX$ and $\|X\|_{\rm HS}=(\Tr X^\dagger X)^{1/2}$ the Hilbert--Schmidt norm, follows by expanding the squared norms and using completeness.  In particular, $S_2=0$ exactly when all cross pairs of projectors commute.

An $n$-cycle scenario consists of $n$ observables $A_0,\dots,A_{n-1}$ with spectra contained in $\{-1,1\}$ such that $A_k$ and $A_{k+1}$ commute, with indices taken modulo $n$ \cite{Araujo2013}. Each commuting pair $(A_k,A_{k+1})$ is a context, and its joint spectral projectors form a projective measurement. At vertex $k$ we apply Eq.~\eqref{eq:E} to the measurements of the two contexts $(A_{k-1},A_k)$ and $(A_k,A_{k+1})$ that share $A_k$, and denote the result by $E_k$; the observables $A_{k-1}$ and $A_{k+1}$ need not commute. Following the additive composition of Ref.~\cite{GunhanAksoyGedik2026}, the cost of the configuration is
\begin{equation}
S_2^{\rm cyc}=-\log_2\prod_k E_k .
\label{eq:cyc}
\end{equation}
Let $B$ be the Bell or noncontextuality operator of the scenario and $b=\lambda_{\max}(B)$ its largest eigenvalue, i.e., the largest value of the inequality over all states for the given observables. For a target value $\beta$ we define
\begin{equation}
S_2^{\min}(\beta)=\inf_{b\ge\beta}S_2^{\rm cyc},
\label{eq:objective}
\end{equation}
where the infimum runs over the configurations of a specified class and dimension. An observed value $\beta$ implies $b\ge\beta$. Thus a bound on Eq.~\eqref{eq:objective} applies to any state in the specified measurement class and dimension. By construction $S_2^{\min}$ is nondecreasing in $\beta$.

\paragraph{Odd cycles.}
For odd $n$ we take $A_k=\openone-2\Pi_k$ with rank-one projectors $\Pi_k=\ket{v_k}\bra{v_k}$ such that $\Pi_k\Pi_{k+1}=0$, and $B=\sum_k\Pi_k$. The noncontextual bound is $\beta_{\rm C}=(n-1)/2$, and the quantum value $\beta_{\rm Q}=n\cos(\pi/n)/[1+\cos(\pi/n)]$ is reached on a qutrit \cite{KCBS2008,Araujo2013,CSW2014}. The KCBS case is $n=5$. For a qutrit ($d=3$), the two measurements at vertex $k$ are $\{\Pi_{k-1},\Pi_k,\openone-\Pi_{k-1}-\Pi_k\}$ and $\{\Pi_k,\Pi_{k+1},\openone-\Pi_k-\Pi_{k+1}\}$. They share $\Pi_k$ and restrict to two orthonormal bases of its orthogonal plane. Their squared overlaps within that plane are $x_k$ and $1-x_k$, where $x_k=|\langle v_{k-1}|v_{k+1}\rangle|^2$ is the squared chord overlap. The unnormalized overlap sum is $dE_k=1+2[x_k^2+(1-x_k)^2]$. It follows that
\begin{equation}
S_2^{\rm cyc}=\sum_k h(x_k),\qquad
h(x)=-\log_2[1-\tfrac43x(1-x)].
\label{eq:h}
\end{equation}

For the KCBS pentagon on a qutrit the restriction to rank one costs no generality when $b>2$. Indeed, if some $\Pi_k$ vanishes, $B$ is the sum of two pairs of mutually orthogonal projectors and $B\le2\openone$. A rank-three projector forces both neighbors to vanish. If some $\Pi_k$ has rank two and its neighbors do not vanish, both neighbors equal $R=\openone-\Pi_k$, the two remaining projectors are orthogonal to $R$ and to each other, so that their sum is at most $\Pi_k$, and again $B\le2\Pi_k+2R=2\openone$.

\paragraph{CHSH.}
The CHSH scenario is the four-cycle $(A_0,B_0,A_1,B_1)$, with $A_0,A_1$ acting on Alice's space $\mathbb C^{d_A}$ and $B_0,B_1$ on Bob's space $\mathbb C^{d_B}$, and
\begin{equation}
B=A_0\otimes(B_0+B_1)+A_1\otimes(B_0-B_1).
\label{eq:bell}
\end{equation}
The local and quantum bounds are $2$ and $2\sqrt2$ \cite{CHSH1969,Tsirelson1980}. Each of the four observables is shared by two contexts, so Eq.~\eqref{eq:cyc} has four factors. At the vertex centered on $B_j$ the two measurements are products of the spectral projectors of $A_0$ (respectively $A_1$) with those of $B_j$. The trace over Bob's factor gives $d_B$, and the energy reduces to the information energy of Alice's two measurements in her local dimension,
\begin{equation}
E_A=\frac1{d_A}\sum_{a,a'}\Tr\big(P_aP'_{a'}P_aP'_{a'}\big),
\label{eq:local}
\end{equation}
where $P_a$ and $P'_{a'}$ are the spectral projectors of $A_0$ and $A_1$. The two vertices centered on Alice give $E_B$ in the same way, and $S_2^{\rm cyc}=-2\log_2(E_AE_B)$.

\section{Dilution in unrestricted dimension}
\label{sec:dilute}

\begin{proposition}\label{prop:dilution}
For the odd cycles and for CHSH, the infimum in Eq.~\eqref{eq:objective} is zero at every target $\beta_{\rm C}\le\beta\le\beta_{\rm Q}$ if the dimension is unrestricted. For CHSH and KCBS it is not attained when $\beta>\beta_{\rm C}$.
\end{proposition}

\begin{proof}
For the odd cycle, start from any realization in dimension $d$ with value $b\ge\beta$. Replace each $A_k$ by $A_k\oplus\openone_D$, i.e., $\Pi_k$ by $\Pi_k\oplus0_D$. The extra sector contributes zero to $B=\sum_k\Pi_k$, so the maximal value is unchanged. In each of the two measurements at vertex $k$ only the third projector acquires the summand $\openone_D$, which adds $D$ to $\sum_{i,j}\Tr(P_iQ_jP_iQ_j)$. Thus
\begin{equation}
E_k'=\frac{dE_k+D}{d+D}\longrightarrow 1\qquad(D\to\infty).
\label{eq:dilution}
\end{equation}
This construction preserves the rank of each $\Pi_k$.

For CHSH, pad each local space separately with a block on which both of its observables are $+\openone$. The Bell operator is block diagonal with respect to the pairs of local sectors. On a pair that contains a new sector, the two observables of one party are the identity and the block has norm at most $2$, so the original maximal value $b\ge2$ is preserved. By Eq.~\eqref{eq:local} the energies are $E_A$ and $E_B$, which transform as in Eq.~\eqref{eq:dilution} with $d$ replaced by $d_A$ and $d_B$.

Finally, $S_2^{\rm cyc}=0$ requires $E_k=1$ at every vertex. By Eq.~\eqref{eq:comm}, $A_{k-1}$ then commutes with $A_{k+1}$ for all $k$. For $n=4$ and $n=5$ this makes all observables commute, which excludes $b>\beta_{\rm C}$.
\end{proof}

Proposition~\ref{prop:dilution} is a property of the objective and not of a proof technique: no method that is sound in arbitrary dimension can certify a positive lower bound on $S_2^{\rm cyc}$ from $\beta$ alone. This includes the semidefinite hierarchies for correlations \cite{NPA2007,NPA2008} and for normalized trace polynomials \cite{KlepMagronVolcic2022}. The bounds below therefore either fix the dimension (Theorems~\ref{thm:chsh} and \ref{thm:kcbs}) or remove the normalization (Proposition~\ref{prop:deficit}).  For the regular KCBS pentagram, Eq.~\eqref{eq:dilution} takes the cost from $2.72657$ bits at $d=3$ to $0.0067943$ bits at $d=1003$, with $b=\sqrt{5}$ throughout [Fig.~\ref{fig:main}(b)].

\section{CHSH}
\label{sec:chsh}

\begin{theorem}\label{thm:chsh}
Let $A_0,A_1$ and $B_0,B_1$ be observables on $\mathbb C^2$ each, with $A_i^2=B_j^2=\openone$. For $2\le\beta\le2\sqrt 2$,
\begin{equation}
S_2^{\min}(\beta)=4\log_2\!\frac{8}{12-\beta^2}.
\label{eq:chsh}
\end{equation}
For $\beta>2$, the minimum is attained exactly by the configurations with $\sin\theta_A=\sin\theta_B=\sqrt{\beta^2/4-1}$, where $\theta_A\in[0,\pi]$ is the angle between the Bloch vectors of $A_0$ and $A_1$ and $\theta_B$ that between the Bloch vectors of $B_0$ and $B_1$. At $\beta=2$, commuting local pairs achieve zero cost.
\end{theorem}

\begin{proof}
If one of the four observables is $\pm\openone$, then $\|B\|\le2$. For $b>2$ each observable is therefore of the form $\bm a\cdot\bm\sigma$, with $\bm a$ a unit Bloch vector and $\bm\sigma$ the vector of Pauli matrices. Write $s_A=\sin\theta_A$ and $s_B=\sin\theta_B$. Landau's identity \cite{Landau1987},
\begin{equation}
B^2=4\openone-[A_0,A_1]\otimes[B_0,B_1],
\label{eq:landau}
\end{equation}
holds for all observables with $A_i^2=B_j^2=\openone$. The commutator $[A_0,A_1]$ has eigenvalues $\pm2is_A$, so $B^2$ has eigenvalues $4\pm4s_As_B$. Conjugation by $\bm n\cdot\bm\sigma$, with $\bm n$ orthogonal to both of Alice's Bloch vectors, maps $B$ to $-B$; the spectrum of $B$ is thus symmetric and
\begin{equation}
b=2\sqrt{1+s_As_B}.
\label{eq:bchsh}
\end{equation}
For a qubit, Eq.~\eqref{eq:local} gives $E_A=\cos^4(\theta_A/2)+\sin^4(\theta_A/2)=1-s_A^2/2$, and likewise for Bob, so that
\begin{equation}
S_2^{\rm cyc}=-2\log_2\big[(1-s_A^2/2)(1-s_B^2/2)\big].
\label{eq:chshcost}
\end{equation}
Set $\gamma=\beta^2/4-1$, so that $b\ge\beta$ reads $s_As_B\ge\gamma$. Since
\begin{equation}
\Big(1-\frac{s_A^2}2\Big)\Big(1-\frac{s_B^2}2\Big)=\Big(1-\frac{s_As_B}2\Big)^2-\frac{(s_A-s_B)^2}2 ,
\label{eq:amgm}
\end{equation}
the product of the two energies is at most $(1-\gamma/2)^2=[(12-\beta^2)/8]^2$, with equality if and only if $s_A=s_B=\sqrt\gamma$.
\end{proof}

Equation~\eqref{eq:chshcost} also shows that the largest cost of any two-qubit configuration is $4$ bits, attained when both local pairs have orthogonal Bloch vectors. This is the value at the Tsirelson bound and the one reported for the Bell-optimal settings in Ref.~\cite{GunhanAksoyGedik2026}. Near the local bound, $S_2^{\min}(\beta)=(2/\ln2)(\beta-2)+O((\beta-2)^2)$.

\begin{figure*}[t]
\centering\includegraphics[width=0.94\textwidth]{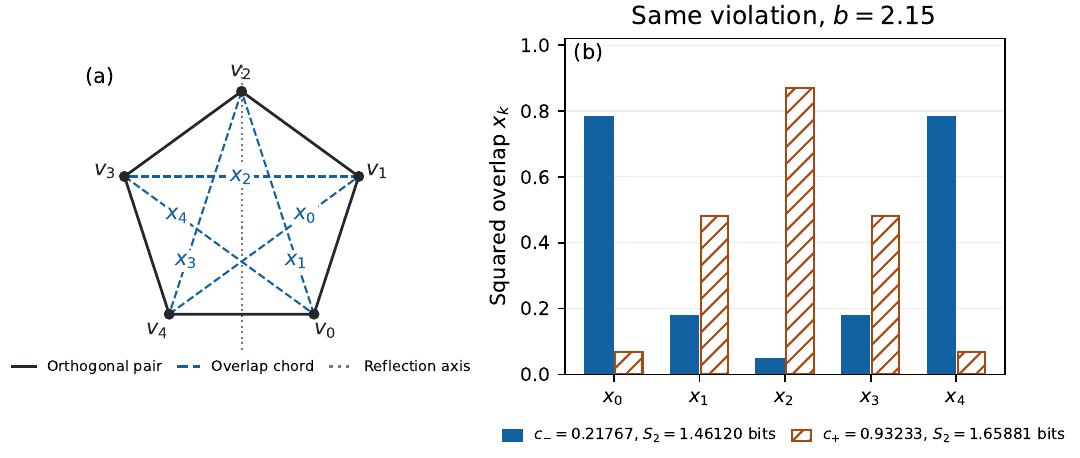}
\caption{\label{fig:kcbs}
(a) KCBS cycle in the labeling of Eq.~\eqref{eq:chart}. Each solid edge joins orthogonal rays. The dashed chord labeled $x_k$ joins $v_{k-1}$ and $v_{k+1}$. For the mirror-symmetric configurations, the reflection exchanges $v_0$ with $v_4$ and $v_1$ with $v_3$, while $v_2$ is fixed. The drawing represents the incidence relations between rays.
(b) Squared chord overlaps of the two mirror-symmetric solutions at $b=2.15$. Their spectra coincide. The lower branch $c_-$ gives the smaller cost. The plotting code was developed with assistance from
OpenAI Codex.}
\end{figure*}

\begin{proposition}\label{prop:deficit}
Let $A_0,A_1$ on $\mathbb C^{d_A}$ and $B_0,B_1$ on $\mathbb C^{d_B}$ be observables with $A_i^2=B_j^2=\openone$, with arbitrary finite $d_A,d_B\ge2$, and let
\begin{equation}
\mathcal D=\sum_{k}d\,(1-E_k),\qquad d=d_Ad_B,
\label{eq:deficit}
\end{equation}
be the deficit, summed over the four vertices; by Eq.~\eqref{eq:comm}, $\mathcal D$ is half the sum of the squared Hilbert--Schmidt norms of the commutators of the context projectors. If $b\ge\beta$ with $2\le\beta\le2\sqrt2$, then
\begin{equation}
\mathcal D\ \ge\ 2(\beta^2-4).
\label{eq:extensive}
\end{equation}
For $\beta>2$, equality holds if and only if $d_A=d_B=2$ and the settings are those of Theorem~\ref{thm:chsh}.
\end{proposition}
\begin{proof}
Jordan's lemma decomposes each local space into subspaces of dimension one or two that are invariant under both local observables \cite{Jordan1875,Masanes2006}. A two-dimensional subspace on which one of the two observables is $\pm\openone$ splits further into two one-dimensional ones. We label Alice's two-dimensional blocks by $i$ and Bob's by $j$, and denote by $s_{A,i}$ and $s_{B,j}$ the sines of the angles between the two Bloch vectors in each block. In a two-dimensional block the sum in Eq.~\eqref{eq:local} equals $2-s^2$, and in a one-dimensional block it equals $1$. Hence $d_A(1-E_A)=\sum_is_{A,i}^2$, and with two vertices per party
\begin{equation}
\mathcal{D}=2d_B\sum_i s_{A,i}^2+2d_A\sum_j s_{B,j}^2 .
\label{eq:deficitblocks}
\end{equation}
The Bell operator is block diagonal with respect to the pairs of local blocks. Its largest eigenvalue is $2\sqrt{1+s_{A,i}s_{B,j}}$ on a pair of two-dimensional blocks, by Eq.~\eqref{eq:bchsh}, and at most $2$ if either block is one-dimensional. Indeed, replacing one local pair by scalar signs leaves a signed multiple of twice an observable on the other side. If $b\ge\beta>2$, some pair $(i,j)$ therefore has $s_{A,i}s_{B,j}\ge\gamma$, and with $d_A,d_B\ge2$
\begin{equation}
\mathcal D\ge4\big(s_{A,i}^2+s_{B,j}^2\big)\ge8s_{A,i}s_{B,j}\ge8\gamma=2(\beta^2-4).
\end{equation}
Since $s_{A,i}$ and $s_{B,j}$ are positive, equality in the first step requires $d_A=d_B=2$, in the second $s_{A,i}=s_{B,j}$, and in the third $s_{A,i}s_{B,j}=\gamma$. At $\beta=2$ the bound is attained by commuting local pairs in any local dimensions.
\end{proof}

Unlike $S_2^{\rm cyc}$, the quantity $\mathcal D$ cannot be diluted: by Eq.~\eqref{eq:deficitblocks}, padding one party with a commuting sector leaves its own sum unchanged and increases the prefactor of the other party's sum. The deficit $\mathcal D$ is state independent. In the notation of Eqs.~(28) and (29) of Ref.~\cite{GunhanGedik2026}, the operational quantity $D(G_k,\rho)$ for the context pair $G_k$ in state $\rho$ obeys $D(G_k,\rho)\le(\kappa_k/\sqrt d)\sqrt{d(1-E_k)}$, where $\kappa_k$ is the spectral prefactor defined there.

\section{Exact qutrit KCBS trade-off}
\label{sec:kcbs}

\begin{theorem}\label{thm:kcbs}
Consider rank-one projectors $\Pi_k=\ket{v_k}\bra{v_k}$ on $\mathbb C^3$, $k=0,\dots,4$, with $\Pi_k\Pi_{k+1}=0$, and let $c_*=(\sqrt5-1)/2$ and $h$ be as in Eq.~\eqref{eq:h}.

(a) For $2\le\beta\le\sqrt5$,
\begin{align}
S_2^{\min}(\beta)&=h(c^2)+2h\big(c/(1+c)\big)+2h(1-c),
\label{eq:sc}\\
c=c_-(\beta)&=\frac12\left[\beta-1-\sqrt{\frac{(\beta-1)(5-\beta^2)}{3-\beta}}\,\right].
\label{eq:cminus}
\end{align}
The function $c_-$ increases from $0$ to $c_*$ on $[2,\sqrt5]$, and its inverse is
\begin{equation}
\beta(c)=\frac{3+c}{2}
  +\frac12\sqrt{\frac{1+3c-5c^2+c^3}{1+c}},\qquad0\le c\le c_*.
\label{eq:betac}
\end{equation}

The minimum is attained by the mirror-symmetric pentagon of Eq.~\eqref{eq:reconstruct} and, for $\beta>2$, only by it, up to a unitary and a cyclic relabeling.

(b) Every configuration satisfies $S_2^{\rm cyc}\le S_*$, where
\begin{equation}
S_* =5\log_2\!\frac{3}{11-4\sqrt5}
       \simeq2.72657\ {\rm bits},
\label{eq:sstar}
\end{equation}
with equality only for the regular pentagram, for which $b=\sqrt5$.
\end{theorem}

Badzi\k{a}g \emph{et al.} derived the characteristic polynomial and noted that the real symmetric pentagons realize every allowed spectrum \cite{Badziag2011}. They gave the eigenvalues in terms of $s=\sin a$. Equation~\eqref{eq:betac} is their largest eigenvalue with $c=s^2$, also given by Soeda \emph{et al.} \cite{Soeda2013}. What is new here is the selection of the cost-minimizing and cost-maximizing configurations at fixed spectrum, and the inversion in Eq.~\eqref{eq:cminus}. The proof occupies Secs.~\ref{sec:invariants}--\ref{sec:proofkcbs}.

\subsection{Chart and two overlap invariants}
\label{sec:invariants}

For $b>2$, no two nonadjacent rays are parallel. Indeed, if $v_0$ and $v_2$ coincide as rays, the two orthogonal rays $v_3,v_4$ span their complement. Then $B=2\Pi_0+(\openone-\Pi_0)+\Pi_1$ and $b=2$. In the remaining configurations a unitary maps $v_0,v_4$ to $e_1,e_2$, where $e_1,e_2,e_3$ is the standard basis. Residual diagonal phases make $v_2=(\sqrt p,\sqrt q,\sqrt w)$ with $p+q+w=1$. The remaining rays are fixed by orthogonality, as $v_1\parallel e_1\times v_2$ and $v_3\parallel v_2\times e_2$; these are unique because $v_2$ is parallel to neither $e_1$ nor $e_2$. The real chart therefore covers the complex qutrit problem. Its squared chord overlaps are
\begin{equation}
\begin{gathered}
(x_0,x_1,x_2,x_3,x_4)\\
 =\left(\frac{w}{1-p},p,\frac{pq}{(1-p)(1-q)},q,\frac{w}{1-q}\right).
\end{gathered}
\label{eq:chart}
\end{equation}
Figure~\ref{fig:kcbs}(a) shows this labeling. The chart is equivalent to the two-angle description of Ref.~\cite{Badziag2011}. The overlaps satisfy $x_k=(1-x_{k+2})(1-x_{k+3})$ for all $k$, the relations of the \emph{pentagramma mirificum} noted in Theorem~10(a) of Ref.~\cite{Wu2026}, which Eq.~\eqref{eq:chart} satisfies identically.

Let
\begin{equation}
 \tau=\frac{pqw}{(1-p)(1-q)},\qquad
 u=\sum_{i<j}x_i x_j .
\label{eq:invariants}
\end{equation}
The first invariant satisfies $\sum_k x_k=2-\tau$ and $\prod_kx_k=\tau^2$. As the orthogonality cycle leaves no triangle of nonzero pair overlaps, $\Tr B^3=5+6\sum_kx_k$, while $\Tr B=5$ and $\Tr B^2=5+2\sum_k x_k$ \cite{Badziag2011}. The characteristic equation, equivalent to that in Ref.~\cite{Badziag2011}, is
\begin{equation}
(\lambda-1)(\lambda-2)^2-\tau(3-\lambda)=0 .
\label{eq:spectral}
\end{equation}
For $\tau>0$ the left-hand side is negative at $\lambda=2$ and positive for $\lambda\ge3$, so $2<b<3$ and
\begin{equation}
\tau=\frac{(b-1)(b-2)^2}{3-b},
\label{eq:taub}
\end{equation}
which increases strictly with $b$ on $(2,3)$ and is equivalent to Theorem~10(b) of Ref.~\cite{Wu2026}. By the inequality between the arithmetic and geometric means, $\tau^2=\prod_kx_k\le[(2-\tau)/5]^5$, that is, $\tau\le\tau_*=c_*^5=2-5(3-\sqrt5)/2\simeq0.0902$. By Eq.~\eqref{eq:taub} this is the KCBS bound $b\le\sqrt5$ \cite{KCBS2008}. The violating configurations thus have $0<\tau\le\tau_*$ and $p,q,w>0$.

At fixed $\tau$, the product of context energies $P=\prod_k(3-4x_k+4x_k^2)/3^5$ depends only on $u$ [Eq.~\eqref{eq:Pexplicit}]. In particular,
\begin{equation}
3^5\frac{\partial P}{\partial u}
   =-24(40\tau^2-6\tau-36u+63)<0 .
\label{eq:pd}
\end{equation}
The sign follows from Maclaurin's inequality $u\le(2/5)(\sum_kx_k)^2=(2/5)(2-\tau)^2$, which gives $40\tau^2-6\tau-36u+63\ge(27+258\tau+128\tau^2)/5>0$. Minimizing $S_2^{\rm cyc}=-\log_2P$ at fixed violation is therefore equivalent to minimizing $u$.

\subsection{Extremal pentagons}
\label{sec:extremal}
Fix $\tau\in(0,\tau_*]$. Since $(1-p)(1-q)=w+pq$, Eq.~\eqref{eq:invariants} gives $pq=\tau w/(w-\tau)$ and $w>\tau$. Together with $p+q=1-w$ this determines the pair $\{p,q\}$ from $w$, and real solutions exist if and only if
\begin{equation}
g(w)=(1-w)^2(w-\tau)-4\tau w\ge0 .
\label{eq:feasible}
\end{equation}
The cubic $g$ is negative at $w=\tau$ and at $w=1$ and positive for large $w$. It therefore has one root above $1$, and the feasible set $\{w\in(\tau,1):g(w)\ge0\}$ is a closed interval $[w_1,w_2]$. On it $u$ is a rational function of $w$ [Eq.~\eqref{eq:uofw}], the same for $(p,q)$ and $(q,p)$, and attains both extrema. At the end points $g=0$, so $p=q$.  At an interior extremum, the derivative identity
\begin{equation}
 \left.\frac{\mathrm{d}u}{\mathrm{d}w}\right|_\tau
 =-\frac{\displaystyle\prod_{k\in\{0,1,3,4\}}(x_{k-1}-x_{k+1})}
 {w-\tau}
\label{eq:du}
\end{equation}
forces two overlaps a distance two apart to coincide, $x_{k-1}=x_{k+1}$ for some $k\ne2$. The cyclic relabeling $v_j^{\rm new}=v_{j+k-2}^{\rm old}$ leaves $\tau$ and $u$ invariant and makes them $x_1=x_3$, which in the chart of the relabeled configuration again reads $p=q$. Every extremum of $u$ at fixed $\tau$ is therefore a mirror-symmetric pentagon. For $p=q=c/(1+c)$ with $0\le c\le1$, the chord sequence is
\begin{equation}
(x_0,\dots,x_4)=\Big(1-c,\frac{c}{1+c},c^2,\frac{c}{1+c},1-c\Big).
\label{eq:symchords}
\end{equation}
The chart gives an explicit realization with $v_2=(\sqrt{c/(1+c)},\sqrt{c/(1+c)},\sqrt{(1-c)/(1+c)})$. It has a reflection exchanging $v_0$ with $v_4$ and $v_1$ with $v_3$.

The symmetric family has $\tau(c)=c^2(1-c)/(1+c)$. Since $\tau'(c)=2c(1-c-c^2)/(1+c)^2$, this function increases from $0$ to $\tau_*$ on $[0,c_*]$ and decreases back to $0$ on $[c_*,1]$. Equation~\eqref{eq:spectral} thus confirms that the family realizes every allowed spectrum, including the degenerate spectrum at $\tau=0$, and for $0<\tau<\tau_*$ there are exactly two symmetric pentagons, with parameters $c_-<c_*<c_+$. Substituting $\tau(c)$ in Eq.~\eqref{eq:spectral} factorizes the cubic: its roots are $2-c$ and $(3+c)/2\pm\frac12[(1+3c-5c^2+c^3)/(1+c)]^{1/2}$, the largest being $\beta(c)$ of Eq.~\eqref{eq:betac}. Because the two pentagons have the same spectrum, $2-c_-$ and $2-c_+$ are the two eigenvalues other than $b$. The roots of Eq.~\eqref{eq:spectral} sum to $5$ and their pairwise products sum to $8+\tau$, so that, with Eq.~\eqref{eq:taub},
\begin{equation}
c_-+c_+=b-1,\qquad c_-c_+=\frac{(b-1)(b-2)}{3-b}.
\label{eq:sumprod}
\end{equation}
Equivalently, inserting $\tau(c)$ into the characteristic polynomial at $\lambda=b$ and multiplying by $1+c$ gives $(b+c-2)[(3-b)c^2-(3-b)(b-1)c+(b-1)(b-2)]=0$. For $b>2$ the first factor is positive. Solving the quadratic gives Eq.~\eqref{eq:cminus}; $c_+$ has the opposite sign of the root.

\subsection{Proof of Theorem~\ref{thm:kcbs}}\label{sec:proofkcbs}

Appendix~\ref{app:algebra} shows $u(c_-)<u(c_+)$ for $2<b<\sqrt5$, so the lower branch minimizes the cost and the upper branch maximizes it at fixed $b$.  Along the mirror-symmetric family the cost $S(c)=h(c^2)+2h(c/(1+c))+2h(1-c)$ is increasing up to $c_*$ and decreasing after it (Appendix~\ref{app:algebra}). On the lower branch $b$ also increases. Hence the minimum cost at fixed $b$, $S(c_-(b))$, increases with $b$, and the infimum over $b\ge\beta$ in Eq.~\eqref{eq:objective} is attained at $b=\beta$; at $\beta=2$ the configuration $c=0$ has zero cost. For $\beta>2$, strict increase forces $b=\beta$ at every minimum. A minimizer is then an extremum of $u$ at $\tau(\beta)$, hence a mirror-symmetric pentagon, and it lies on the lower branch. After a cyclic shift, $p=q=c_-/(1+c_-)$ fixes the chart and thus all five projectors up to a common unitary. At $\beta=\sqrt5$ the branches coincide. This proves part~(a).

 For part~(b), let $0<\tau<\tau_*$. The maximum of $u$ lies on the upper branch $c_+$. The cost increases with $u$ at fixed $\tau$, and $S(c)$ decreases strictly for $c>c_*$, so every configuration at that $\tau$ has cost at most $S(c_+)<S(c_*)=S_*$. At $\tau=\tau_*$, $\prod_k x_k=\tau_*^2=[(2-\tau_*)/5]^5$. Equality in the arithmetic--geometric mean inequality forces all five $x_k$ equal, which fixes the regular pentagram in the chart. If $b=2$, either two nonadjacent rays coincide, which gives a unit overlap, or the chart applies with $\tau=0$, which gives a zero overlap. In both cases the cost is at most $4h(1/2){}=4\log_2(3/2)<S_*$. This proves part~(b), consistent with rigidity of the maximally violating configuration \cite{Bharti2019}.

\paragraph{Reconstructing the optimum.}
At a target $\beta$, take $c=c_-(\beta)$ from Eq.~\eqref{eq:cminus}, $p=q=c/(1+c)$ and $w=(1-c)/(1+c)$. Take $v_0=e_1$, $v_4=e_2$, $v_2=(\sqrt p,\sqrt q,\sqrt w)$, and
\begin{equation}
\begin{split}
v_1&=\frac{(0,-\sqrt w,\sqrt q)}{\sqrt{1-p}},\\
v_3&=\frac{(-\sqrt w,0,\sqrt p)}{\sqrt{1-q}}.
\end{split}
\label{eq:reconstruct}
\end{equation}
The five projectors are $\Pi_k=\ket{v_k}\bra{v_k}$. A normalized top eigenvector of $B=\sum_k\Pi_k$ is a state that attains the target value. For example, at $\beta=2.15$ the optimal root is $c_-=0.21767$ and $S_2^{\rm cyc}=1.46120$ bits. The root $c_+=0.93233$ gives the same spectrum $\{2.15,1.78233,1.06767\}$ but costs $1.65881$ bits. Figure~\ref{fig:kcbs}(b) shows how the two configurations distribute the squared overlaps differently.

\paragraph{Measurement-order scores.}
With $z_i=x_{i+1}$ and $V=b-2$ in Wu's notation, his Theorem 10 uses the total-variation order score $T_k$ \cite{Wu2026}. For the binary L\"uders measurements at the ends of chord $k$, his Theorem 1 gives
\begin{equation}
T_k=\frac{\|[A_{k-1},A_{k+1}]\|_{\mathrm{op}}}{4}=\sqrt{x_k(1-x_k)},
\label{eq:wu}
\end{equation}
where $\|\cdot\|_{\rm op}$ is the operator norm. Thus $E_k=1-\tfrac43 T_k^2$. Wu's Eq.~(27), $b-2\le\max_k T_kT_{k+1}$ in our notation, is saturated for positive violation only at the regular pentagram, where $T_k^2=\sqrt5-2$. It is asymptotically tight as $b\downarrow2$. Applied to the two chords that realize the maximum, the identity $(1-aT_i^2)(1-aT_j^2)=(1-aT_iT_j)^2-a(T_i-T_j)^2$ with $a=4/3$ bounds their product of energies. Since the other three energies are at most one,
\begin{equation}
S_2^{\rm cyc}\ge-2\log_2\!\big[1-\tfrac43(\beta-2)\big].
\label{eq:wucost}
\end{equation}
Its slope at $\beta=2$ is half the exact one, and at $\beta=\sqrt5$ it gives $1.09$ bits, against $S_*\simeq2.73$ bits.  Equations~\eqref{eq:sc} and \eqref{eq:cminus} give the exact minimum of the summed logarithmic cost throughout $2\le\beta\le\sqrt5$.

\begin{figure*}[t]
\centering\includegraphics[width=0.94\textwidth]{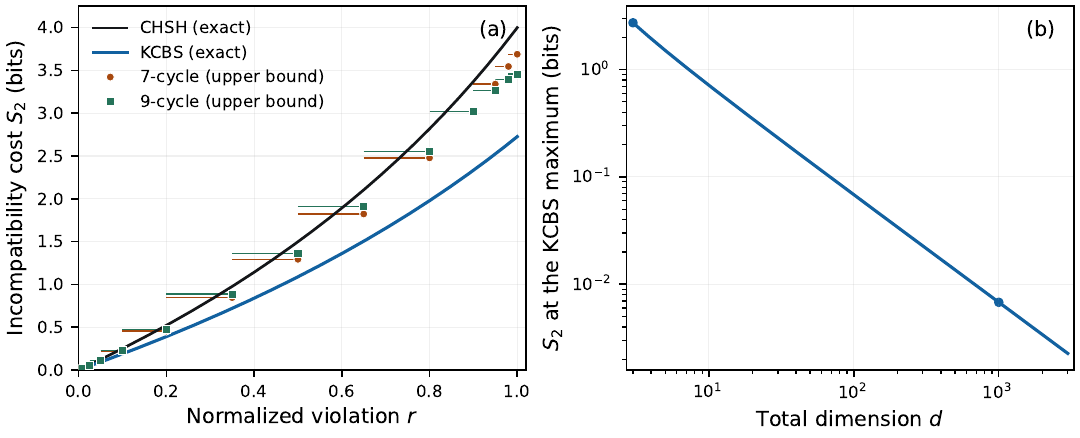}
\caption{\label{fig:main}
(a) Minimum cost versus the normalized violation $r=(\beta-\beta_{\rm C})/(\beta_{\rm Q}-\beta_{\rm C})$. Solid curves: exact results for CHSH on two qubits [Eq.~\eqref{eq:chsh}] and for KCBS on a qutrit [Eqs.~\eqref{eq:sc} and \eqref{eq:cminus}]. For the seven- and nine-cycles, each horizontal segment gives a verified qutrit upper bound on the interval open on the left and closed at the marked right endpoint. The minimum is zero at $r=0$. A segment above the CHSH curve leaves the ordering of the minima undetermined there. Each curve sums over all vertices of its cycle, four for CHSH and $n$ for the $n$-cycle.
(b) Dilution of the regular KCBS pentagram by a commuting summand. The curve is Eq.~\eqref{eq:dilution} at fixed $b=\sqrt5$, starting at $d=3$. The plotting code was developed with assistance from
OpenAI Codex.}
\end{figure*}

The threshold relation follows from $c_-(\beta)=\beta-2+O((\beta-2)^2)$ and $S(c)=16c/(3\ln2)+O(c^2)$. Thus $S_2^{\min}(\beta)=16(\beta-2)/(3\ln2)+O((\beta-2)^2)$. In terms of the normalized violation $r=(\beta-\beta_{\rm C})/(\beta_{\rm Q}-\beta_{\rm C})$, the initial slopes are $1.82$ bits for KCBS and $2.39$ bits for CHSH [Fig.~\ref{fig:main}(a)].

\paragraph{Deficit.}

The dilution of Proposition~\ref{prop:dilution} does not affect the single-vertex deficit $d(1-E_k)$. By Eqs.~\eqref{eq:h} and \eqref{eq:dilution}, $d(1-E_k)=4x_k(1-x_k)=4T_k^2$ for a rank-one qutrit configuration and for all its dilutions. The deficit of Eq.~\eqref{eq:deficit}, with the sum now over the five vertices, is
\begin{equation}
\mathcal D=4\sum_kx_k(1-x_k)=4\big[(2-\tau)-(2-\tau)^2+2u\big],
\label{eq:kcbsdeficit}
\end{equation}
which at fixed $\tau$ increases with $u$. The pentagon that minimizes $S_2^{\rm cyc}$ therefore also minimizes $\mathcal D$, and every rank-one qutrit configuration with $b\ge\beta$ satisfies
\begin{equation}
\mathcal D\ge4\Big[2c(1-c)+\frac{2c}{(1+c)^2}+c^2(1-c^2)\Big],\quad c=c_-(\beta),
\label{eq:kcbsunnorm}
\end{equation}
with equality for the pentagon of Eq.~\eqref{eq:reconstruct}. The right-hand side increases with $c$ on $[0,c_*]$, its derivative being $8(1-c-c^2)(2c^4+4c^3+5c^2+3c+2)/(1+c)^3$. It grows from $0$ at $\beta=2$ to $20(\sqrt5-2)\simeq4.72$ at $\beta=\sqrt5$ and equals $16(\beta-2)+O((\beta-2)^2)$ near threshold. Equation~\eqref{eq:kcbsunnorm} is the counterpart of Proposition~\ref{prop:deficit} for the qutrit pentagon and, since $\mathcal D=4\sum_kT_k^2$ by Eq.~\eqref{eq:wu}, a sharp lower bound on the sum of the squared order scores of Ref.~\cite{Wu2026}.

\section{Seven- and nine-cycles: verified upper bounds}

\label{sec:longer}

We minimized Eq.~\eqref{eq:h} for the seven- and nine-cycles over complex three-component vectors normalized during evaluation. The constraints were cyclic orthogonality and $\lambda_{\max}(\sum_k\Pi_k)\ge\beta$. The targets were the 13 values $r=0.005$, $0.01$, $0.025$, $0.05$, $0.1$, $0.2$, $0.35$, $0.5$, $0.65$, $0.8$, $0.9$, $0.95$, and $0.98$ of the normalized violation. At each target we ran 20 starts of sequential least-squares programming (SLSQP) as implemented in SciPy \cite{SciPy2020}, drawn from random vectors, perturbations of the regular configuration, and continuation from the preceding target. We used analytic first derivatives and retained the lowest-cost candidate whose constraint residuals were within $10^{-9}$. We checked the 26 values in three ways. A second complex search enforced orthogonality by construction, using $2n-8$ real parameters, 200 random starts per target and continuation. Two searches imposed a reflection. For $m=(n-1)/2$ and $R=\mathrm{diag}(1,1,-1)$ we required $v_0$ to lie in the reflection plane and $v_{n-j}=Rv_j$ for $1\le j\le m$. We used SLSQP with 12 starts per target in descending order and 18 in ascending order, then independently scanned a grid of $1400^2$ or $150^3$ points in $m-1$ angles for $n=7$ or 9, respectively, with local refinement. After numerical refinement of the complex search, all three checks agreed with the original costs to within $10^{-9}$ bits. The largest improvement was about $9.26\times10^{-10}$ bits at $n=7$, $r=0.98$. At the other 25 targets the differences were below $10^{-11}$ bits. Anthropic Claude and OpenAI Codex assisted with the
development and testing of separate numerical optimization
programs and exact-arithmetic verification procedures.
The numerical searches and certificate checks were
performed using the computational methods described
in this section and the accompanying code~\cite{Code}.
Further details are provided in the AI Use Disclosure.

Finite-precision feasibility tests alone do not guarantee $b\ge\beta$. For each grid solution we constructed nearby nonzero integer vectors $u_j$ with $u_j^{\mathsf T}u_{j+1}=0$ and the same reflection symmetry. For the exact projectors $\Pi_j=u_ju_j^{\mathsf T}/(u_j^{\mathsf T}u_j)$ we verified, using a nonzero integer vector $w$,
\[
 b\ \ge\ \frac{w^{\mathsf T}Bw}{w^{\mathsf T}w}
       \ >\ \beta_{\rm C}+r(\beta_{\rm Q}-\beta_{\rm C}).
\]
The middle expression is rational. To bound the right-hand side from above, we bisected the unique root $x=\cos(\pi/n)$ in $[4/5,1]$ of $8x^3-4x^2-4x+1$ for $n=7$ or $8x^3-6x-1$ for $n=9$. For the cost we bounded $-\ln(1-y)$ by its first 72 series terms with remainder between zero and $y^{73}/[73(1-y)]$, using $y=1-E_k$ and $y=1/2$ for $\ln 2$. Three programs check all 26 certificates \cite{Code}. Two use the trial state above. The third verifies $\det(t\openone-B)<0$ at a rational $t>\beta$, which implies $b>t$, and encloses the logarithm by repeated squaring with outward rounding. Each certified value bounds $S_2^{\min}$ from above at its target and at every smaller target of the same cycle. At the interior targets, global optimality and the symmetry of all minimizers remain open.

At $r=1/2$ the verified upper bounds, rounded upwards to six decimal places, are $1.293021$ and $1.357767$ bits for $n=7$ and $9$. At $r=0$, alternating two orthogonal basis rays at the first $n-1$ sites and closing the cycle with the third basis ray gives zero cost. At $r=1$, a unit eigenvector of $B$ with eigenvalue $\beta_{\rm Q}$ realizes the quantum maximum. By the odd-cycle self-test of Bharti \emph{et al.}~\cite{Bharti2019}, the rank-one projectors are then related to the regular ones by a common isometry. This preserves $x_k=\Tr(\Pi_{k-1}\Pi_{k+1})=[2\cos(\pi/n)-1]^2$. Equation~\eqref{eq:h} therefore gives the exact qutrit minimum $S_2^{\min}(\beta_{\rm Q})=n h([2\cos(\pi/n)-1]^2)$. Rounded upwards to six decimal places, the values are $3.689359$ and $3.456668$ bits for $n=7$ and $9$, respectively.

For each cycle, let $0=r_0<r_1<\cdots<r_{14}=1$ include the 13 interior targets, and let $U_i$ be the upper bound at $r_i$. If $r_{i-1}<r\le r_i$, every configuration feasible at $r_i$ is feasible at $r$ by Eq.~\eqref{eq:objective}. Thus $U_i$ bounds the entire step, also for $0.98<r\le1$ [Fig.~\ref{fig:main}(a)].

At each positive right endpoint, both cycle bounds lie strictly below the two-qubit CHSH minimum at the same $r$. To see this, set $a=2+41r/50$ and $z=8/(12-a^2)$. Since $\sqrt{2}>1.41$, $\ln 2<0.7$, and $\ln z\ge 2(z-1)/(z+1)$ for $z\ge1$, the CHSH minimum in Eq.~\eqref{eq:chsh} exceeds $(80/7)(z-1)/(z+1)$. At each of the 14 positive targets $r_i$, this rational lower bound exceeds $U_i$ for both cycles~\cite{Code}.

\section{Conclusion}\label{sec:conclusion}
We have determined how small the information-energy cost of Refs.~\cite{GunhanGedik2026,GunhanAksoyGedik2026} can be at a prescribed violation. First, because of its $1/d$ normalization the cost can be diluted to zero at any violation when the dimension is free (Proposition~\ref{prop:dilution}); one dimension-independent alternative is the deficit defined in Eq.~\eqref{eq:deficit}, for which we proved the sharp CHSH bound $\mathcal D\ge2(\beta^2-4)$ (Proposition~\ref{prop:deficit}). Second, on two qubits the minimum CHSH cost is $4\log_2[8/(12-\beta^2)]$: Landau's identity turns the constraint on the violation into a constraint on the product of the two local commutator norms, and the additive cost is minimized by balancing them (Theorem~\ref{thm:chsh}). Third, the more restrictive geometry of the KCBS problem gives a different mechanism. Fixing the spectrum leaves one overlap invariant, the product of the five energies is monotone in it, and its extrema are mirror-symmetric pentagons. This yields the minimum cost in closed form at every violation, Eqs.~\eqref{eq:sc} and \eqref{eq:cminus}, and a proof that the regular pentagram is the unique maximizer of the cost, with $S_*\simeq2.727$ bits (Theorem~\ref{thm:kcbs}); at each target the lower-branch minimizer also minimizes the deficit, Eq.~\eqref{eq:kcbsunnorm}. Fourth, explicit reflection-symmetric qutrit projectors certify upper bounds at the 26 sampled targets for the seven- and nine-cycles. Together with the exact costs at the classical and quantum endpoints, they give stepwise upper bounds over the full range of violations. At all 14 positive right endpoints per cycle, the certified bounds are below the exact two-qubit CHSH minimum at the same normalized violation.

All statements concern ideal projective measurements in the stated dimensions. An exact trade-off for odd $n\ge7$, a sharp deficit bound for general odd cycles in arbitrary dimension, and the extension to higher-rank or unsharp measurements remain open. Other measures, including incompatibility robustness and order scores, quantify different aspects of the measurements \cite{Chen2016,Wu2026}; Eqs.~\eqref{eq:wu} and \eqref{eq:wucost} relate the latter to the present cost.

\section*{Data Availability}
The data and code supporting this study are publicly available on Zenodo~\cite{Code}. The archive includes the numerical search results, rational certificates, verification scripts, a Jupyter notebook, and the code used to generate both figures.
\section*{Conflicts of Interest}
The authors declare no conflicts of interest.

\section*{AI Use Disclosure}
Anthropic Claude Opus 5.5 assisted with drafting the initial manuscript, developing the dilution argument and the two-qubit CHSH theorem, re-deriving the mirror-symmetric KCBS parametrization and eigenvalue formula, evaluating the associated cost, and performing the initial seven- and nine-cycle numerical searches. OpenAI Codex (GPT-6.2) assisted with the literature comparison, development and verification of the global KCBS proof, independent numerical verification, preparation of the reproduction code and figures, and revision of the manuscript.

Claude Fable 5.2 (Anthropic) assisted with a critical review of the proofs and of the presentation, with an independent re-derivation of the identities and numerical values using separately written code, including the independent seven- and nine-cycle searches, with the inversion in Eq.~\eqref{eq:cminus}, with an independent exact-arithmetic check of the 26 upper-bound certificates, and with revision of the manuscript.

OpenAI Codex also assisted with a further independent check of the algebra, a reflection-constrained numerical search, construction and verification of rational upper-bound certificates, preparation of the code archive and revision of the text. OpenAI Codex helped derive and verify the stepwise bounds, revise Fig.~\ref{fig:main}(a), check the quantum endpoint and compare the certified bounds with the two-qubit CHSH minimum. Claude Fable 5.2 also checked the interval assignments, endpoint costs and plotted segments, and independently verified the quantum-endpoint argument and the 28 comparisons with the two-qubit CHSH minimum.

The AI tools were instructed to develop separate implementations and compare the results with the original data. The authors take full responsibility for the accuracy,
originality, and integrity of this work.

\appendix
\section{Algebra for the KCBS optimization}
\label{app:algebra}

\paragraph{Product at fixed spectrum.}
Let $f(z)=\prod_k(z-x_k)$. Substitution of Eq.~\eqref{eq:chart}, with $\tau$ and $u$ as in Eq.~\eqref{eq:invariants}, gives
\begin{align}
f(z)={}&z^5-(2-\tau)z^4+u z^3 \nonumber\\
 &-(u+\tau^2+\tau-1)z^2
    +\tau(2\tau+1)z-\tau^2 .
\label{eq:overlapPoly}
\end{align}
The roots of $3-4z+4z^2$ are $z_\pm=(1\pm i\sqrt2)/2$. Therefore $3^5P=4^5 f(z_+)f(z_-)$, that is,
\begin{align}
3^5P={}&432u^2-(960\tau^2-144\tau+1512)u+576\tau^4\nonumber\\
&-352\tau^3+1908\tau^2-252\tau+1323 .
\label{eq:Pexplicit}
\end{align}
Differentiating with respect to $u$ gives Eq.~\eqref{eq:pd}.

\paragraph{Reduction to reflection symmetry.}
Since $pq=\tau w/(w-\tau)$, $u$ is a rational function of $w$ for fixed $\tau$. A form convenient for differentiation is
\begin{equation}
u=1+w(1+\tau-w)+\frac{\tau(1-\tau)}{w}
-\frac{\tau^2}{w^2}+\frac{\tau^2}{w-\tau}.
\label{eq:uofw}
\end{equation}
Differentiation and substitution of Eq.~\eqref{eq:chart} give Eq.~\eqref{eq:du}. The same result follows without Eq.~\eqref{eq:uofw} from the Jacobian ratio $(u_p\tau_q-u_q\tau_p)/(w_p\tau_q-w_q\tau_p)$, where subscripts denote partial derivatives with respect to $p$ and $q$.

\paragraph{Branch comparison.}
For the symmetric family,
\begin{equation}
 u(c)=\frac{-2c^5+c^4+c^2+4c+1}{(1+c)^2}.
\label{eq:uc}
\end{equation}
For distinct roots $c_-,c_+$ at common $\tau$, set $s=c_-+c_+$. Equality of the two $\tau$ values gives $c_-c_+=s(s-1)/(2-s)$, in agreement with Eq.~\eqref{eq:sumprod} for $s=b-1$.

Substituting this expression for $c_-c_+$ gives
\begin{align}
 u(c_+)-u(c_-)
  &=\frac{(c_+-c_-)(s^2+2s-4)^2}
 {(2-s)^3(1+c_-)^2(1+c_+)^2} \nonumber\\
  &{}=\frac{(c_+-c_-)(5-b^2)^2}{(3-b)^3(1+c_-)^2(1+c_+)^2} .
\label{eq:branch}
\end{align}
The expression is strictly positive for $2<b<\sqrt5$, where $(c_+-c_-)^2=(b-1)(5-b^2)/(3-b)>0$.

\paragraph{Monotonicity.}
Let $S(c)$ be the cost on the symmetric family. Its derivative and the factors that determine its sign are
\begin{equation}
\begin{aligned}
\ln2\, S'(c)&=\frac{24(1-c-c^2)\,Q(c)}{D(c)},\\
Q(c)&=16c^6+4c^5+2c^4+3c^2+c+6,\\
D(c)&=(1+c)(3c^2+2c+3)\\
    &\quad{}\times(4c^2-4c+3)(4c^4-4c^2+3).
\end{aligned}
\label{eq:Sprime}
\end{equation}
Both polynomials are positive on $[0,1]$ (the quadratic factors of $D$ have negative discriminants), so $S'(c)$ changes sign only at $c_*$.  The main algebraic identities of Sec.~\ref{sec:kcbs} and of this Appendix, starting from the five vectors of the chart, are checked symbolically by the accompanying scripts.
\renewcommand{\bibsection}{
\end{document}